\documentclass{pazh2col-utfeng}

\usepackage{graphicx}

\begin{document}

\authors[BESKIN and ISTOMIN]{
  \nextauth[beskin@lpi.ru]{V. S. Beskin}{1,2},
  \nextauth{A. Yu. Istomin}{2,1}
}

\titles[ON THE STATISTICS OF RADIO PULSARS]{ON THE STATISTICS OF FAST, NON-MILLISECOND RADIO PULSARS}

\affiliations{
  {\small\itshape $^{1}$P.N. Lebedev Physical Institute of the Russian Academy of Sciences, Moscow, Russia} \\
  {\small\itshape $^{2}$Moscow Institute of Physics and Technology (National Research University), Dolgoprudny, Russia}
}

\def\postupila{Astronomy Letters, 2026 (in press)}

\def\journame{Astronomy Letters, 2026 (in press)}

\wideabstract{The possibility of using radio pulsars with periods ranging from 0.03 to 0.5 seconds to determine key aspects of their evolution is discussed. This range is chosen because it excludes millisecond pulsars, whose evolution differs from that of ordinary pulsars, and because the period distribution of pulsars within this interval can be described by a simple power-law relationship, which facilitates the use of an analytical approach based on the kinetic equation. Assuming that the visibility function is independent of pulsar luminosity, the distribution of radio pulsars according to their initial periods was determined; this, in turn, made it possible to determine the distribution of observed pulsars on the inclination angle between their magnetic and rotational axes. Wherein, the result obtained by Kniazev et al. (2024) was confirmed, according to which the statistics of pulsars with orthogonal interpulses strongly suggest an evolution of the inclination angle toward $90^{\circ}$.}

\keywords{short-period radio pulsars, interpulse pulsars}



\section*{INTRODUCTION}

Nearly 60 years have passed since the discovery of radio pulsars (Hewish et al., 1968). However, it is only recently -- thanks to the commissioning of the FAST (Wang et al., 2023) and MeerKAT (Posselt et al., 2023) telescopes, which have effectively doubled the number of known pulsars (reaching a total of 4,503 by the end of 2026{\footnote{According to ATNF catalogue (Manchester et al., 2005).}}) --- that it has become possible to conduct a representative statistical analysis of specific groups of sources that share characteristic properties. As will be shown later, this possibility can play a critically important role in the analysis of various models of radio pulsar evolution.

Indeed, while in the study by Novoselov et al. (2020) the distribution of orthogonal interpulse pulsars by period $P$ could only be analyzed with a bin size of $\Delta P = 0.5$ s, the work of Kniazev et al. (2024) examined this distribution using a significantly smaller period interval, $\Delta P = 0.1$ s. Based on this, a cautious conclusion was drawn: the observed number of such pulsars in the 0.03–0.5 second range ($\approx 4\%$) supports the hypothesis that the angle between the magnetic axis and the rotation axis evolves toward $90^{\circ}$—a scenario in which this model predicts an expected relative frequency of $4$--$6\%$ for orthogonal interpulse pulsars in this period range—rather than toward $0^{\circ}$ (for which the model predicts no more than $1$--$2\%$).

It should be recalled that the choice of this particular range of periods was motivated, on the one hand, by the fact that the distribution of all observed pulsars within this range follows a simple power law: $N^{\rm obs}(P) \propto P^{0.5}$ (Arzamasskiy et al., 2017), which allows for the application of an analytical method based on the kinetic equation. On the other hand, millisecond pulsars—whose evolution differs from that of ordinary pulsars (Bisnovatyi-Kogan, Komberg, 1976)—were excluded. This approach made it possible not only to determine the distribution of pulsars $N(P, \chi, B)$ in terms of their period $P$, the inclination angle $\chi$ between the magnetic and rotation axes, and the magnetic field $B$, but also to significantly refine our understanding of the initial distributions of pulsars with respect to their period, $Q_{P}(P)$, and inclination angle, $Q_{\chi}(\chi)$.

On the other hand, a significant uncertainty in the conclusions reached thus far has stemmed from the fact that the visibility function $V^{\rm vis}$ --- which describes the probability of detecting a radio pulsar with a given set of parameters --- has not been determined with sufficient reliability. Indeed, the observed pulsar distribution function $N_{\rm obs}(P, \chi, B)$ must be related to the true distribution function $N(P, \chi, B)$ by the following relationship:
\begin{equation}
    N_{\rm obs}(P, \chi, B) = V^{\rm vis}(P, \chi, B) N(P, \chi, B).
    \label{Nobs}
\end{equation}
 Wherein, the visibility function $V^{\rm vis}$ is typically expressed as $V^{\rm vis} = V_{\rm beam}^{\rm vis}V_{\rm lum}^{\rm vis}$, where the geometric visibility function $V_{\rm beam}^{\rm vis}(P, \chi, B)$ relates to the probability that an observer’s line of sight intersects the pulsar’s directivity pattern, while the term $V_{\rm lum}^{\rm vis}(P, \chi, B)$ is associated with luminosity (since we cannot detect distant, faint sources). Given that the width of the emission beam
 \begin{equation}
 W_{\rm rad} = \frac{W_{\rm rad}^{(0)}}{\sqrt{P}},
 \label{Wobs}
\end{equation}
 where $W_{\rm rad}^{(0)} \approx 3^{\circ}$--$5^{\circ}$, was well known (Rankin, 1983, 1990; Maciesiak et al., 2012), we immediately obtain
 \begin{equation}
    V_{\rm beam}^{\rm vis}(P, \chi) = \frac{W_{\rm rad}^{(0)}}{\sqrt{P}}\sin\chi.
    \label{Vbeam}
\end{equation}
 
 As for the visibility function $V_{\rm lum}^{\rm vis}(P, \chi, B)$, it was long believed that it depends significantly on the period $P$: $V_{\rm lum}^{\rm vis} \propto P^{-1}$. This conclusion was drawn from numerous studies (see, for example, Malov, Malov, 2006; Bates et al., 2014) which posited that the radio luminosity depends on the period as $L_{\rm rad} \propto P^{-1}$. Consequently, for a disk distribution of pulsars in the Galaxy, we indeed obtain $V_{\rm lum}^{\rm vis} \propto L_{\rm rad} \propto P^{-1}$.

However, as we show below in Section 2, there is, in fact, virtually no dependence of luminosity $L$ on period $P$ for observed fast radio pulsars. Since the previously used visibility function $V_{\rm lum}^{\rm vis}$ depended significantly on the period, all earlier results concerning the initial distributions of the period $Q_{P}(P)$ and the inclination angle $Q_{\chi}(\chi)$ required substantial adjustment. 

Consequently, it became necessary to re-examine our previous findings regarding the number of orthogonal interpulse pulsars --- and, by extension, the conclusion as to which evolutionary model is to be preferred. This is addressed in Section 3, which employs an analytical method based on a kinetic equation, and in Section 4, where the analysis relies on a numerical Monte Carlo method. The results demonstrate that, even after these adjustments, the preferred evolutionary model remains the one in which the inclination angle $\chi$ tends toward $90^{\circ}$.  

\section*{LUMINOSITY VISIBILITY FUNCTION }

As noted above, for a uniform disk distribution of pulsars in the Galaxy, the visibility function $V_{\rm lum}^{\rm vis}$ connected with the inability to detect faint, distant sources has traditionally been estimated as $V_{\rm lum}^{\rm vis} \propto L_{\rm rad}$. Consequently, given the empirical relationship $L_{\rm rad} \propto P^{-1}$, it has long been assumed that $V_{\rm lum}^{\rm vis} \propto P^{-1}$. This significant dependence of the visibility function $V_{\rm lum}^{\rm vis}$ on the period $P$, which was previously derived with a high degree of uncertainty, now requires re-evaluation.

To this end, we performed a statistical test of the hypothesis regarding the dependence of the pseudo-luminosity $L_L$ on the period $P$, using a homogeneous dataset from the MeerKAT data (Posselt et al., 2023) --- specifically, 1,170 sources at frequency \mbox{$\nu \approx 1300$ MHz,} taken from their Table 5. In our analysis, we employed the Kolmogorov-Smirnov test and regression analysis, restricting the sample 
to non-millisecond pulsars with periods \mbox{$0.03~{\rm s} < P < 0.5~{\rm s}$.}

On the other hand, if we assume that luminosity does not depend on the period, then the distributions of pseudo-luminosity across samples covering different period ranges should be indistinguishable. Therefore, to investigate whether such a dependence exists, we conducted a comparative analysis of a sample of pulsars divided into three groups based on their period --- $0.03$--$0.25$ s, \mbox{$0.25$--$0.35$ s,} and \mbox{$0.35$--$0.5$ s} --- each containing approximately the same number of pulsars.

\begin{figure}[ht]
\centering
   \includegraphics[width=0.95\columnwidth]{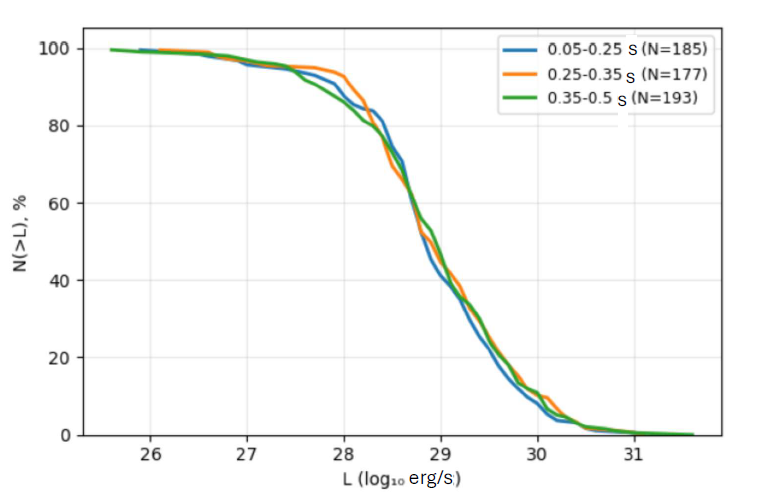}
   \caption{The observed cumulative distribution of pseudo-luminosity $L_{L}$ (Posselt et al., 2023) in the period range $0.03~{\rm s} < P < 0.5~{\rm s}$.
        }
    \label{fig1}    
\end{figure}

As shown in Fig.~\ref{fig1}, the cumulative distributions for different groups within the period range under consideration, $0.03~{\rm s} < P < 0.5 ~{\rm  s}$, are visually indistinguishable. A difference in the distributions emerges only for pulsars with periods exceeding this range. The results of the Kolmogorov-Smirnov test are presented in Table~\ref{tab:ks_results_2}.

As we can see, the $p$-values exceed the $0.05$ threshold, which allows us to consider the hypothesis that the luminosity distribution 
is the same across different period intervals. Indeed, the coefficient of determination $R^2 = 0.022$ --- obtained from a linear regression in logarithmic coordinates over the same range --- indicates that the the period explains almost none of the variance in luminosity. Given that the luminosity spans six orders of magnitude, this low $R^2$ value suggests that the influence of the period on luminosity is extremely weak, if it exists at all.

Thus, it can be concluded that the pseudo-luminosity of pulsars in the period range from 0.03 to 0.5 seconds depends only weakly on the period. Consequently, the visibility function $V_{\rm lum}^{\rm vis}$ --- which is related to luminosity --- can be assumed to be constant within this range. This implies that all our previously obtained results concerning the distribution of radio pulsars in terms of period and inclination angle must be re-evaluated.

\begin{table}[ht]
\centering
\caption{Comparison of luminosity distributions using the Kolmogorov-Smirnov test}
\begin{tabular}{lccc}
\hline
Comparison of groups by period & $p$-value \\
\hline
$0.05{-}0.25$~s -- $0.25{-}0.35$~s & $0.96$\\
$0.25{-}0.35$~s --  $0.35{-}0.5$~s  & $0.78$\\
$0.05{-}0.25$~s -- $0.35{-}0.5$~s  & $0.63$\\
\hline
\end{tabular}
\label{tab:ks_results_2}
\end{table}

\section*{KINETIC EQUATION METHOD}

Let us now turn to an analysis of a sample of fast pulsars; the observed distribution of these objects will help us refine their initial periods $P$ and magnetic inclination angles $\chi$. In this approach --- unlike in our previous work (Arzamasskii et al., 2017; Novoselov et al., 2020) --- we set $V_{\rm lum}^{\rm vis}(P, \chi, B) = 1$. In other words, as demonstrated in the previous Section, we do not account for the dependence of the probability of detecting radio pulsars on their luminosity.

Recall that the true distribution function of neutron stars, $N(P, \chi, B)$ --- under the assumption that there is no evolution of the magnetic field (an assumption that appears reasonable for the range of periods we have chosen) --- must satisfy a kinetic equation
\begin{equation}
\label{eq:main}
\frac{\partial }{\partial P} (N \, \dot{P}) + \frac{\partial}{\partial \chi} (N \, \dot{\chi}) = Q(P, \chi, B),
\end{equation}
in which we assume that the initial values of the period $P$, the inclination angle $\chi$, and the magnetic field $B$ are independent of one another: \mbox{$Q(P, \chi, B) = Q_{P}(P)Q_{\chi}(\chi)Q_B(B)$.} Here, $Q(P, \chi, B)$ is the pulsar birth rate in the Galaxy, which, as the distribution function $N(P, \chi, B)$, is assumed to be time-independent. Consequently, as demonstrated in the work of Beskin et al. (2021), the solution to the kinetic equation (\ref{eq:main}) factors into a product of functions of $P$, $\chi$, and $B$; this allows the distribution of the magnetic field to be analyzed independently of the other variables. We will make significant use of this important point in what follows.

Furthermore, it should be noted that an analytical solution to equation (\ref{eq:main}) is made possible both by the relatively simple expressions for the derivatives $\dot{P}$ and $\dot{\chi}$ and by the existence of evolutionary invariants of motion that relate the period $P$ to the inclination angle $\chi$. 

Two models will be examined below: the MHD model (Spitkovsky, 2006; Philippov et al., 2014) and the Beskin-Gurevich-Istomin (BGI) model (1984; 1993). In the MHD models, energy losses are expressed as
\begin{equation}
W_{\rm tot}^{\rm MHD} \approx \frac{1}{4}\frac{B_0^2\Omega^4 R^6}{c^3}(1+\sin^2\chi),
\end{equation}
whereas the invariant of motion has the form
\begin{equation}
I^{\rm MHD} = \frac{P\sin\chi}{\cos^2\chi} = {\rm const}.
\label{IMHD}
\end{equation}
As a result, we have
\begin{eqnarray}
\dot P & \approx & \pi^2 \frac{B_{0}^{2}R^{6}}{I_{\rm r} c^{3}}\frac{(1+\sin^{2}\chi)}{P}, \label{MHD_P} \\
\dot\chi & \approx & -\pi^2 \frac{B_{0}^{2}R^{6}}{I_{\rm r} c^{3}} \frac{\sin\chi \cos\chi}{P^2},
\label{MHD_chi}
\end{eqnarray}
where $I_{\rm r}$ is the moment of inertia of the neutron star. 

On the other hand, in the BGI model (Beskin et al., 1984; 1993), the energy loss for inclination angles $\chi$ that are not too close to $90^{\circ}$ can be expressed as
\begin{equation}
W_{\rm tot}^{{\rm BGI}}
\approx \frac{f_{\ast}^2}{4}\frac{B_{0}^{2}\Omega^{4}R^{6}}{c^{3}}Q_{\rm BGI}\cos^{2}\chi,
\label{totBGI}
\end{equation}
where the dimensionless area of the polar cap $f_{\ast}$ changes from 1.59 to 1.96 as the angle $\chi$ changes from $0^{\circ}$ to $90^{\circ}$, and
\begin{equation}
Q_{\rm BGI} = A \, P^{15/14}B_{12}^{-4/7}\cos^{2d-2}\chi.
\label{QBGI}
\end{equation}
Here and in what follows, the period $P$ is measured in seconds, the magnetic field $B_{12}$ in units of $10^{12}$ G, and the constants $A$ and $d$ are taken to be $A \approx 0.7$ and $d \approx 0.75$ (Novoselov et al., 2020). Therefore, by virtue of the invariant of motion
\begin{equation}
I^{\rm BGI} = \frac{P}{\sin\chi} = {\rm const},
\label{IBGI}
\end{equation}
we finally obtain
\begin{eqnarray}
\dot P & \approx & \pi^2 f_{\ast}^2Q_{\rm BGI}(P, \chi,B)\frac{B_{0}^{2}R^{6}}{I_{\rm r} c^{3}} \, \frac{\cos^{2}\chi}{P}, 
\label{BGI_P} \\
\dot\chi & \approx & \pi^2f_{\ast}^2 Q_{\rm BGI}(P, \chi,B)\frac{B_{0}^{2}R^{6}}{I_{\rm r} c^{3}} \, \frac{\sin\chi \cos\chi}{P^2}.
\label{BGI_chi}
\end{eqnarray}
It should be emphasized that the asymptotic expression (\ref{QBGI}), derived under the assumption $Q_{\rm BGI} < 1$, is valid precisely within the range of short periods and strong magnetic fields that we are considering.

As a result, the solutions to the kinetic equations are written in the form (Beskin et al., 2021)
\begin{eqnarray}
N^{{\rm MHD}} (P, \chi, B) = \frac{P^2 }{\cos^3 \chi} \frac{Q_B(B)}{B^2}
\label{kin1} \\
\times \int\limits_\chi^{\pi/2}
\frac{\cos^2 x}{\sin x}Q_\chi(x)Q_P\left(P \frac{\sin \chi}{\cos^2 \chi}\frac{\cos^2 x}{\sin x} \right) {\rm d}x,
\nonumber \\
N^{{\rm BGI}}(P, \chi, B) = \frac{P}{\sin^{2}{ \chi} \cos^{2d-1} \chi} \frac{Q_B(B)}{B^{10/7}}
\label{kin2} \\
\times \int\limits_0^\chi Q_\chi(x) Q_P\left( P \frac{\sin x}{\sin \chi}\right) \sin x \, {\rm d} x.
\nonumber
\end{eqnarray}
First of all, let us note that in both cases the dependence on the magnetic field $B$ reduces to a multiplicative factor. Therefore, within the range of small periods we are considering  the dependence on the magnetic field does not affect the angular distribution in which we are interested.

As a result, in both cases, if the birth function $Q_P(P)$ is a power-law function of its argument, the distribution function $N(P, \chi, B)$ will also be a power-law function of $P$. Consequently, by virtue of (\ref{Vbeam}), this also applies to the observed distribution function $N_{\rm obs}(P, \chi) = \int N_{\rm obs}(P, \chi, B){\rm d}B$. As previously noted, this is indeed the case for pulsars in the period range $0.03~{\rm s} < P < 0.5~{\rm s}$.

\begin{figure}[ht]
\begin{center}
   \includegraphics[width=0.9\columnwidth]{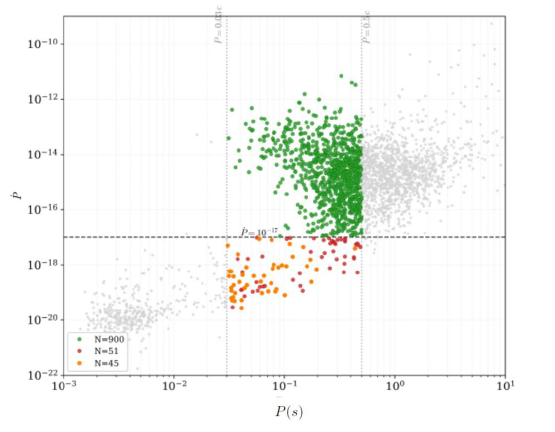}
   \caption{$P$--$\dot P$ diagram for pulsars from ATNF catalogue v2.8.0 (Manchester et al., 2005). Dotted lines indicate the boundaries of the range $0.03~{\rm s} < P < 0.5~{\rm s}$, while the dashed line represents the separation between populations at a value of $\dot P = 10^{-17}$.
   }
   \label{fig:ppdot}
\end{center}
\end{figure}

\begin{figure}[ht]
\centering
   \includegraphics[width=0.9\columnwidth]{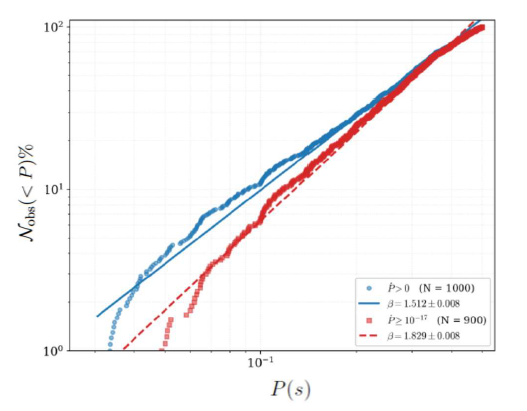}
   \caption{Observed cumulative distributions of pulsars, ${\cal N}_{\rm obs}(<P) = \int^{P} N_{\rm obs}(P'){\rm d}P'$, as a function of period $P$ in the range from 0.03 to 0.5 seconds, for the full sample and for pulsars with ${\dot P} > 10^{-17}$.}
   \label{fig3_N_P} 
\end{figure}

Here, however, we need to make one important clarification. In the study by Arzamaskiy et al. (2017), no filter based on the period derivative, $\dot{P}$, was applied to this range of periods (which, it should be recalled, was chosen to reject millisecond pulsars). Nevertheless, as shown in Fig.~\ref{fig:ppdot}, according to ATNF catalogue (Manchester et al., 2005), pulsars with \mbox{$\dot{P} < 10^{-17}$} in the period range \mbox{$0.03~{\rm s} < P < 0.5~{\rm s}$} actually belong to the population of millisecond pulsars (Biryukov et al., 2012). Further evidence for this is the fact that approximately half of these pulsars are members of binary systems.

It is important to note that these sources significantly increase the relative number of pulsars with periods $P < 0.2$ s, thereby potentially altering the observed distribution $N_{\rm obs}(P)$ in a noticeable way. Indeed, as shown in Fig.~\ref{fig3_N_P}, the cumulative distribution ${\cal N}_{\rm obs}(<P) = \int^{P} N_{\rm obs}(P'){\rm d}P'$ for a sample of $N = 900$ pulsars --- obtained by rejecting one hundred pulsars that lie below the line \mbox{$\dot P = 10^{-17}$} --- differs significantly from the corresponding distribution for the full sample of $N = 1000$ pulsars. In the latter case --- which is fully consistent with the work of Arzamaskiy et al. (2017) --- we find a power-law dependence, ${\cal N}_{\rm obs}(P) \propto P^{\beta}$, with an exponent of $\beta = 1.51 \pm 0.01$. However, for the sample defined by the condition $\dot P \ge 10^{-17}$, a power-law dependence ${\cal N}_{\rm obs}(P) \propto P^{\beta}$ also holds, but with an exponent of $\beta = 1.83 \pm 0.01$.

Using the analytical expressions (\ref{kin1})--(\ref{kin2}) and assuming that the visibility function $V_{\rm lum}^{\rm vis}$ is independent of the period (so we can put $V_{\rm lum}^{\rm vis} = 1$), we obtain for $V_{\rm beam}^{\rm vis} = W_0 P^{-1/2}\sin\chi$
\begin{eqnarray}
N_{\rm obs}(P)=\int_0^{\pi/2} V_{\rm beam}^{\rm vis}(P,\chi) N(P,\chi)\,d\chi 
\nonumber \\
\propto P^{-1/2}\int_0^{\pi/2} \sin\chi\,N(P,\chi)\,d\chi.
\label{NNN}
\end{eqnarray}
Consequently, assuming a power-law dependence for the birth functions on the period, $Q_P(P) \propto P^{\alpha}$ (where the period $P$ is the only variable in the integrand), we conclude that in the MHD model, the birth function $Q_P^{\rm MHD}(P)$ must take the form $Q_P^{\rm MHD}(P) \propto P^{-0.67}$, whereas in the BGI model, $Q_P^{\rm BGI}(P) \propto P^{0.33}$. This yields
\begin{eqnarray}
&N_{\rm obs}^{{\rm MHD}} (P, \chi)  =  P^{0.83} \frac{(\sin\chi)^{0.33}}{(\cos\chi)^{1.66}}
\nonumber \\
& \times \int\limits_\chi^{\pi/2} 
\frac{(\cos x)^{0.66}}{(\sin x)^{0.33}}Q_\chi(x){\rm d}x, 
 \label{fin1}  \\
 &N_{\rm obs}^{{\rm BGI}}(P, \chi)   =  P^{0.83}\frac{1}{(\sin\chi)^{1.33} (\cos \chi)^{2d-1}}
 \nonumber \\
    &\times \int\limits_0^{\chi}  (\sin x)^{1.33}  \, Q_\chi(x){\rm d} x.
\label{fin2}
\end{eqnarray}
We do not write out the normalization coefficients here, since in what follows we will only need the functional form of the distribution with respect to the angle $\chi$.

Thus, based on the observed power-law dependence ${\cal N}_{\rm obs}(P) \propto P^{\beta}$ for the sample of radio pulsars under consideration (and also by virtue of the simple power-law forms of the evolution laws and the visibility function), we have uniquely determined the pulsar birth functions $Q_{P}(P)$. It should be emphasized, however, that this applies only to a narrow range of periods: \mbox{$0.03~{\rm s} < P < 0.5~{\rm s}$.} Consequently, we shall not compare our results here with other studies concerning the initial period distribution of radio pulsars (see, for example, Popov, Turolla, 2012; Igoshev et al., 2022), as such a comparison would require a separate discussion.

Ultimately, as we can see, the only uncertainty in the expressions for the observed distribution functions lies in the angular birth probability, $Q_\chi(\chi)$. In our previous work (Novoselov et al., 2020) --- which, incidentally, assumed that $V^{\rm vis}_{\rm lum} \propto P^{-1}$ --- it was shown that, within the MHD model, the observed distribution of the angle $\chi$ is consistent with the assumption that $Q^{\rm MHD}_\chi(\chi) \approx$ const, whereas the BGI model yields $Q^{\rm BGI}_\chi(\chi) \approx \sin\chi$. Since 
we have no actual information regarding the true angular birth function $Q_\chi(\chi)$, both dependencies will be used in the following analysis.

\section*{MONTE CARLO METHOD}

Before moving on, two additional important points should be noted. First, in the BGI model, to correctly describe the evolution of pulsars with inclination angles $\chi$ close to $90^{\circ}$, it is necessary to account for an additional braking torque associated with currents flowing along the separatrix (Beskin et al., 2017; Novoselov et al., 2020). This contribution is represented by a small term $C$ in equation for $\dot{P}$
\begin{equation}
\dot{P}_{-15} = \frac{B_{12}^2}{P}\bigl(Q_{\rm BGI}\cos^2\chi + C\bigr),
\label{BGI_mod}
\end{equation}
where $C = \varepsilon P^{-1/2}$ and $\varepsilon \sim 0.01$. Wherein, the evolution of the angle $\chi$ must now be governed by the relation{\footnote{In the work of Novoselov et al. (2020), this correction to $\dot{\chi}$ was not taken into account, as it remains small when $\chi \rightarrow 90^{\circ}.$}}
\begin{equation}
\dot\chi = \pi^2f_{\ast}^2 \frac{B_{0}^{2}R^{6}}{I_{\rm r} c^{3}} \, \frac{\sin\chi \cos\chi}{P^2} (Q_{\rm BGI} - C).
\label{BGI_chinew}
\end{equation}
It can be easily derived from the general evolution equation (Beskin et al., 1984, 1993)
\begin{eqnarray}
I_{r}\dot{\Omega} & = & -K_{\parallel}\cos\chi - K_{\perp}\sin\chi,
\\
I_{r}\Omega\dot{\chi} & = & -K_{\perp}\cos\chi + K_{\parallel}\sin\chi,
\end{eqnarray}
where $K_{\parallel}$ and $K_{\perp}$ are the torques parallel and perpendicular to the magnetic moment of the neutron star.

\begin{figure}[h]
\centering
   \includegraphics[width=\columnwidth]{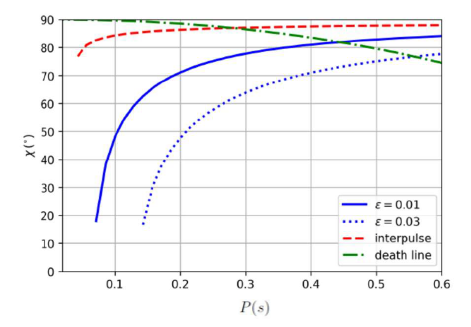}
   \caption{Boundaries of the applicability range for the kinetic equation method, as applied to the BGI model, are shown for two different values of $\varepsilon$ with $B_{12} = 1$. The dash-dotted line represents the death line \mbox{$Q_{\rm BGI} = 1$,} while the dashed line marks the lower boundary of the parameter range within which an interpulse can be observed. }
   \label{fig:BGI}
\end{figure}

Therefore, in the BGI model, for angles $\chi$ close to $90^\circ$, the correction term $C$ in equation (\ref{BGI_mod}) becomes the dominant factor: it prevents $\dot{P}$ from vanishing and, consequently, precludes the strong accumulation of pulsars near $\chi = 90^\circ$. However, in this regime, we can no longer employ relation (\ref{kin2}), as the kinetic equation method itself --- which relies on the existence of the constant of motion $I^{\rm BGI}$ (\ref{IBGI}) --- is no longer applicable.

As shown in Fig.~\ref{fig:BGI}, for the period range under consideration, $0.03~{\rm s} < P < 0.5~{\rm s}$, the condition for the applicability of the kinetic approach, $Q_{\rm BGI}\cos^2\chi < C$ for $d = 0.75$ 
\begin{equation}
\cos\chi < 0.06 \,\varepsilon^{2/3}_{0.01}A^{-2/3}_{0.7} B_{12}^{8/21} P^{-22/21}
\label{QBGIC}
\end{equation}
is not satisfied for most angles $\chi$ close to $90^{\circ}$. Moreover, it cannot be used when analyzing the number of orthogonal interpulse pulsars (see below), which --- as shown in Fig.~\ref{fig:BGI} --- always lie in a region where the correction $C$ is the dominant factor.

Secondly, in the BGI model, a significant role is played by the so-called death line, which effectively corresponds to the classical Ruderman-Sutherland pair-production threshold. The relevant condition can be expressed as $Q_{\rm BGI} = 1$ (Novoselov et al., 2020)
\begin{equation}
\cos\chi < 0.5 A^2_{0.7}B_{12}^{-8/7} P^{15/7},
\label{gapRS}
\end{equation}
which indicates a strong dependence of the position of the death line on the angle $\chi$. As can be seen from Fig.~\ref{fig:BGI}, for the entire sample of pulsars within the considered period range of $0.03\,{\rm s} < P < 0.5\,{\rm s}$, the death line can be neglected; however, it begins to play a key role in determining the relative number of orthogonal interpulse pulsars (Kniazev et al., 2024).

On the other hand, no additional constraints need to be imposed within the MHD model. Indeed, the equations of motion (\ref{MHD_P})--(\ref{MHD_chi}) are valid for any value of the angle $\chi$. As for the death line, it depends only weakly on the angle $\chi$ in this model and, consequently, lies outside the range of short periods under consideration. This is because, within the MHD framework, the longitudinal electric field—which governs the creation of secondary plasma—is linked to the electric current circulating within the magnetosphere (Timokhin, 2010; Ben{\' a}{\v c}ek et al., 2024) which, in turn, exhibits only a weak dependence on the angle $\chi$ (Spitkovsky, 2006).

Thus, for the BGI model, the Monte Carlo method emerges as the only adequate approach for describing pulsars with short periods; this method allows for the incorporation of both the exact equations of motion (\ref{BGI_mod})–(\ref{BGI_chinew}) and the constraints associated with the death line. We also applied the Monte Carlo method to the MHD model, which served to verify its viability. For both models, the aforementioned power-law distributions $Q_{P}(P)$ were used as initial distributions.

As for the initial distributions in the angle $\chi$, they were chosen either as $Q_{\chi}(\chi) = $ const or as \mbox{$Q_{\chi}(\chi) = \sin\chi$.} The distribution of the magnetic field, in turn, was chosen to be the same as in the work of Beskin et al. (2021) --- that is, with a power-law tail at large values of $B$
\begin{equation}
Q_{B}(B) \propto B^{-1.4}.
\label{QBB}
\end{equation}
For the BGI model, the death line $Q_{\rm BGI} = 1$, which depends on the magnetic field, was also taken into account.

\begin{figure}[ht]
    \centering
    \includegraphics[width=\columnwidth]{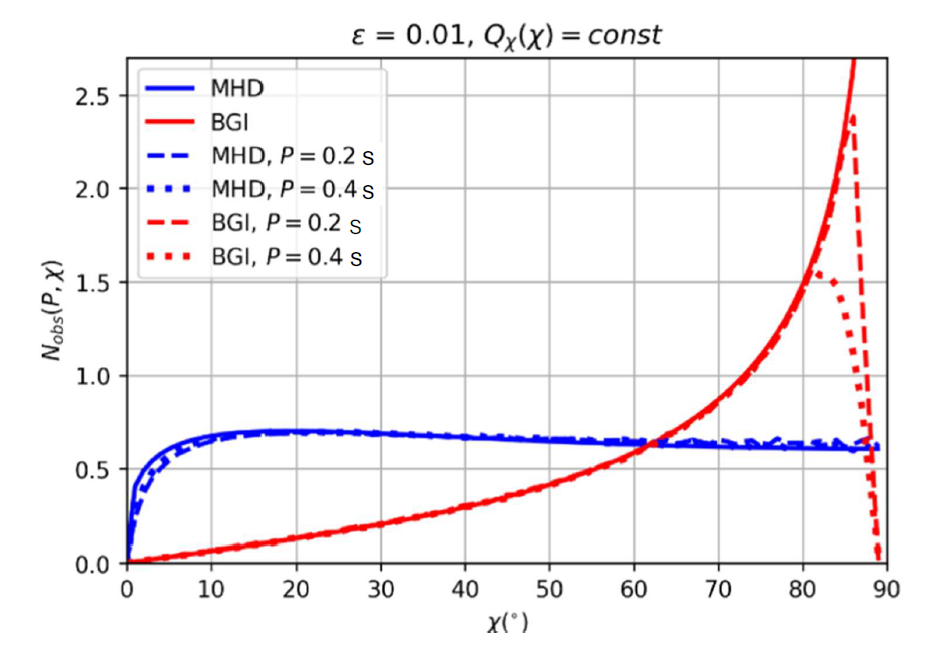}   
    \vspace{0.1cm} 
    \includegraphics[width=\columnwidth]{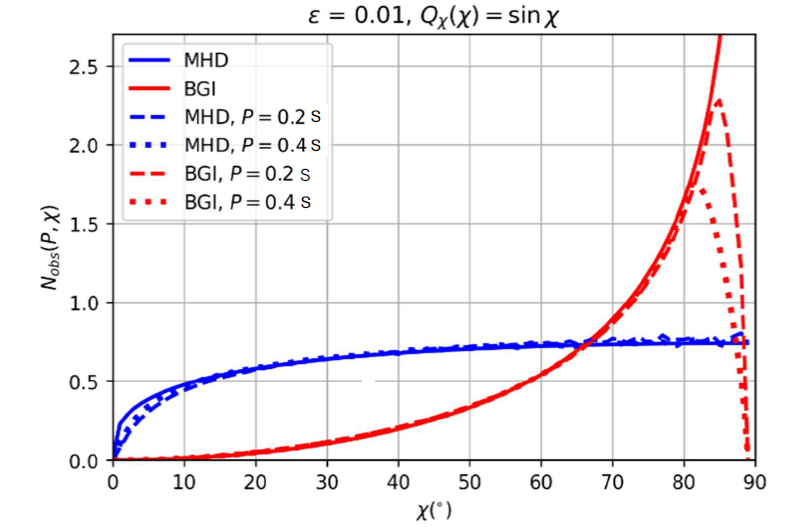}
    \caption{Distributions $N_{\rm obs}(P, \chi)$ for two birth functions, $Q_\chi(\chi) = $ const (top) and $Q_\chi(\chi) = \sin\chi$ (bottom), obtained both by solving the kinetic equation (solid lines) and via the Monte Carlo method (dashed and dotted lines).}
    \label{fig5}
\end{figure}

Figure~\ref{fig5} shows the distributions $N_{\rm obs}(\chi)$ for various evolution models, obtained both by solving the kinetic equation and by using the Monte Carlo method. The normalization is chosen such that the observed distributions $N_{\rm obs}(P, \chi)$, derived via the kinetic equation approach, satisfy the normalization condition $\int_0^{\pi/2} N_{\rm obs}(P, \chi) {\rm d}\chi = 1$.

As we can see, for the MHD model, there is excellent agreement between these two methods; for the BGI model, however, the Monte Carlo method --- as one would expect --- yields a significantly smaller number of pulsars at angles $\chi$ close to $90^{\circ}$. This is due both to the influence of the death line and to the fact that, thanks to the correction term $C$, the period derivative does not vanish, which prevents any significant accumulation of pulsars in this range of angles. It has also been confirmed that, if the death line is neglected, the distributions of the angle $\chi$ become independent of the period $P$.

\section*{ORTHOGONAL INTERPULSE PULSARS}

What is particularly important for us here is that the resulting angular distributions provide a direct prediction for the number of pulsars with orthogonal interpulse pulsars --- that is, they allow for a test of the theory’s predictions against observational data. Indeed, as is well known (Manchester, Taylor, 1977), an interpulse (i.e., emission from the second magnetic pole) can be observed if the angle $\chi$ between the magnetic axis and the rotation axis differs from $90^\circ$ by less than half the width of the emission beam, $W_{\rm rad}$ (\ref{Wobs}){\footnote{We do not discuss here scenarios involving a non-dipolar magnetic field or a dipole offset from the center of the neutron star (Turolla et al., 2015; Bilous et al., 2019).}}. The boundary of this region is indicated by a dashed line in Fig. \ref{fig:BGI}. As we can see, within the BGI model, it is necessary to account for the correction term $C$ in the expression for the period derivative $\dot{P}$ (Eq. \ref{BGI_mod}) when considering this region.

\begin{table*} 
\caption{The observed number of orthogonal interpulse pulsars from FAST and MeerKAT surveys across various period ranges (expressed as a percentage of the total in each range) is presented, alongside predictions from MHD and BGI models for two sets of values for $W_{\rm rad}^{(0)}$ and $Q_{\chi}(\chi)$. Also provided are the critical magnetic field values $B_{12}^{\rm cr}(P)$ and the fraction of pulsars $k(P)$ with $B > B^{\rm cr}(P)$ within the period range of 0.1 s to 0.5 s.}
\vspace{0.3cm}
\centering
\begin{tabular}{|c|c|c|cccc|cccc|c|c|}
\hline
 & FAST & MeerKAT &  & $p_{\rm MHD}$ &  &  &  & $p^{\prime}_{\rm BGI}$ &  & &   $k(P)$ &  $B_{12}^{\rm cr}(P)$\\
$W_{\rm rad}^{(0)}$ &  &  & $3^{\circ}$ & & $5^{\circ}$ & & $3^{\circ}$ & & $5^{\circ}$ & & &\\
$Q_{\chi}(\chi)$ &  &  &  1 &  $\sin\chi$ & 1 &  $\sin\chi$ &  1 &  $\sin\chi$ & 1 & $\sin\chi$ &  &\\
\hline
0.1--0.2 s & 15.6 & 9.0 &  1.8  & 2.1 & 2.9 & 3.6 & 14.9 & 17.0 & 19.1 & 21.8   &  0.67 & 0.3 \\
0.2--0.3 s & 8.3 & 7.4 & 1.4 & 1.7 & 2.4 & 2.9  & 8.1 & 9.3 & 10.4 & 11.9 & 0.38  & 1.0 \\
0.3--0.4 s & 4.8 & 3.7 &  1.2 & 1.5 & 2.1 & 2.5  &  2.9 & 3.3 & 3.7 & 4.2 & 0.17 & 2.2 \\
0.4--0.5 s & 1.2 & 0.9 &  1.1 & 1.4 & 1.9 & 2.3  &  1.0 & 1.1 & 1.3 & 1.4 & 0.08 & 3.9 \\
\hline
\end{tabular}
\label{table2}
\end{table*}

As shown in the work of Kniazev et al. (2024), data from the FAST and MeerKAT surveys make it possible to determine the statistically significant relative number of orthogonal interpulse pulsars within specific narrow period ranges with a width of 0.1 s (see Table~\ref{table2}). Here, unlike in our previous study, the percentage of orthogonal pulsars is calculated relative to the number of pulsars within each narrow range, rather than relative to the total number of pulsars with periods between 0.03 s and \mbox{0.5 s.} Furthermore, we do not present data for the \mbox{0.03–0.1 s} range because, as can be seen in Fig.~\ref{fig3_N_P}, the power-law dependence $N(P)$ is noticeably disrupted within this period range.

Recall that in the study by Novoselov et al. (2020) --- in which luminosity visibility function was defined as $V_{\rm lum}^{\rm vis} \propto P^{-1}$ --- it was concluded that, within the MHD model, the proportion of orthogonal interpulse pulsars in the range \mbox{$0.03~{\rm s} < P < 0.5~{\rm s}$} should not exceed 1\%, 
whereas the BGI model predicts their quantity to be in the 2–4\%. Given that the proportion of interpulse pulsars observed by the FAST and MeerKAT telescopes in this range is 4--5\%, Kniazev et al. (2024) concluded that the observational data support the BGI model. It is clear that in the case we are considering, where $V_{\rm lum}^{\rm vis} = $ const, this conclusion requires revision.

First, let us determine the relative number of observed orthogonal interpulse pulsars, under the assumption that the emission consists of a fully filled narrow cone with a width of $W_{\rm rad} = W_{\rm rad}^{(0)}/\sqrt{P}$. In this case, an interpulse can be observed when the angle $\chi^{\prime} = \pi/2 - \chi$ becomes less than $W_{\rm rad}/2$. The range of angles within which an observer will see emission from both poles is then $2(W_{\rm rad}/2 - \chi^{\prime})$, such that the probability of observing an interpulse for a given angle $\chi$ (provided that one of the two pulses is observed) is $1 - 2\chi^{\prime}/W_{\rm rad}$. Consequently, we obtain the following expression for the total probability:
\begin{equation}
p = \int_{\pi/2 - W_{\rm rad}/2}^{\pi/2} \left(1 - \frac{2\chi^{\prime}}{W_{\rm rad}}\right) N_{\rm obs}(P, \chi, B){\rm d}\chi.
\label{p}
\end{equation}

\begin{figure}[ht]
\centering
   \includegraphics[width=\columnwidth]{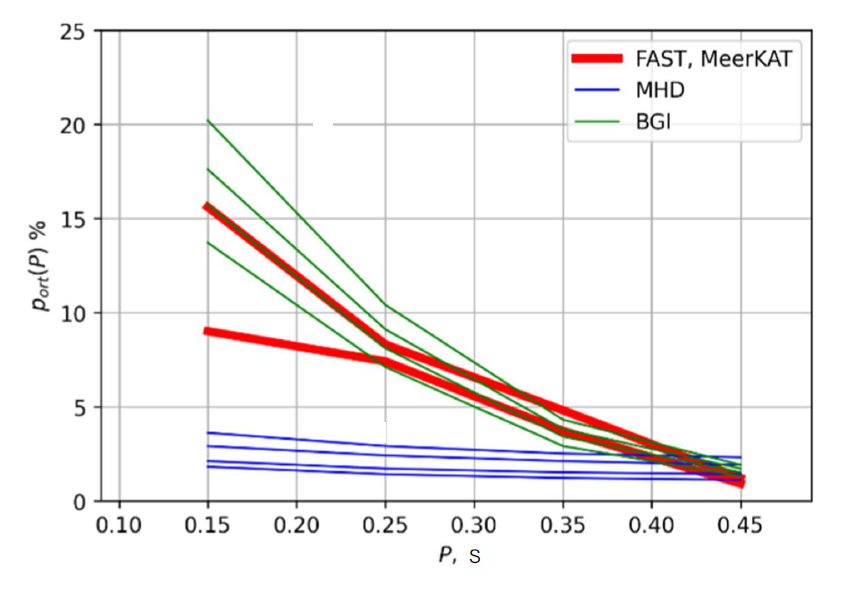}
   \caption{The relative number of orthogonal interpulse pulsars (as a percentage, from Table \ref{table2}) observed by the FAST and MeerKAT telescopes, along with predictions from the MHD and BGI models, determined using formulas (\ref{pMHD}) and (\ref{pBGIprime}) for $d = 0.75$ and $\varepsilon = 0.01$.}
   \label{fig6} 
\end{figure}

As a result, in the MHD model, we obtain for $W_{\rm rad} \ll 1$
\begin{equation}
p_{\rm MHD} = \frac{W_{\rm rad}^{(0)}}{4\sqrt{P}}N_{\rm obs}^{\rm MHD}(P,\pi/2).
\label{pMHD}
\end{equation}
Wherein, $Q_{\chi}(\chi) = \sin\chi$, we have \mbox{$N_{\rm obs}(\pi/2) = 0.73$,} while for $Q_{\chi}(\chi) = $ const, we obtain $N_{\rm obs}(\pi/2) = 0.60$ (see Fig.~\ref{fig5}). As for the BGI model --- for which, as follows from relation (\ref{fin2}) with $d = 0.75$, the asymptotic behavior is $N(P, \chi) \approx {\cal C}(\chi^{\prime})^{-1/2}$ --- we ultimately obtain
\begin{equation}
p_{\rm BGI} = \frac{2\sqrt{2}}{3} {\cal C}\frac{(W_{\rm rad}^{(0)})^{1/2}}{P^{1/4}}.
\label{pBGI}
\end{equation}
In this case, for $Q_{\chi}(\chi) = \sin\chi$, we have \mbox{${\cal C}_{\sin\chi} \approx 0.72$,} and ${\cal C}_{\rm const} \approx 0.63$ for $Q_{\chi}(\chi) =$ const.

As can be seen from Table~\ref{table2} (see also Fig.~\ref{fig6}), the MHD model yields an excessively small fraction $p_{\rm MHD}$ (\ref{pMHD}) of orthogonal interpulse pulsars. Furthermore, it predicts a much more gradual decline in this fraction as the period $P$ increases. It is also worth noting that the MHD model contains virtually no free parameters.

As for the BGI model, the expression (\ref{pBGI}) for $p_{\rm BGI}$ does not yet account for the influence of the death line. In this case, the point is that the creation of particles does not occur for all values of the magnetic field. As demonstrated by Kniazev et al. (2024), the BGI model provides the following condition for the potential observation of a second pulse
\begin{equation}
P < a \, B_{12}^{16/37},
\label{BGIort}
\end{equation}
where $a \approx 0.25$. This condition is derived from the general relation (\ref{gapRS}) by replacing $\cos\chi$ with $W_{\rm rad}/2$. The values $B_{12}^{\rm cr}(P) = a^{37/16}P^{37/16}$ for $a = 0.25$, calculated for the midpoints of the period ranges under consideration, are also presented in Table~\ref{table2}.

As a result, the prediction of the BGI model should be written as
\begin{equation}
p_{\rm BGI}^{\prime} = k(P) \, p_{\rm BGI},
\label{pBGIprime}
\end{equation}
where $k(P)$ is the fraction of pulsars in a given period range that have a magnetic field exceeding $B_{12}^{\rm cr}(P)$. According to the Ruderman-Sutherland model, the creation of a secondary electron-positron plasma is possible only in pulsars with such magnetic fields. The values of $k(P)$ can be easily determined directly from ATNF catalog for the complete sample of observed pulsars within the corresponding period range. These values are also presented in Table~\ref{table2}. Consequently, as we can see, the predictions of the BGI model, derived using relation (\ref{pBGIprime}), show a much better agreement with observational data.

\section*{CONCLUSION}

Thus, it has been shown above that the result obtained by Kniazev et al. (2024) regarding the evolution of the inclination angle between the magnetic dipole axis and the rotation axis is relatively insensitive to the visibility function $V_{\rm lum}^{\rm vis}$. The relative number of orthogonal interpulse pulsars and their dependence on the period $P$ provide fairly strong evidence in favor of the BGI model. It should be emphasized that the discussion here concerns not so much specific models as their fundamental properties --- namely, the direction of the evolution of the inclination angle $\chi$.

Indeed, unless one assumes that all radio pulsars are born with inclination angles close to $90^{\circ}$, any model in which the inclination angle decreases over time (alignment) -- meaning the observed distribution function $N_{\rm obs}(\chi)$ lacks a singularity at $\chi = 90^{\circ}$ --- would imply that the relative number of pulsars satisfying the necessary condition for the detection of an interpulse, $\chi^{\prime} < W_{\rm rad}/2$, cannot exceed 2--3\%. This stands in direct contradiction to observational data: the FAST observatory has discovered that approximately 15\% of pulsars with a period in the 0.1–0.2 s range are orthogonal (meaning they exhibit interpulses). Agreement with observations can only be achieved in a model where the inclination angle increases over time (counter-alignment), such that pulsars accumulate near $90^{\circ}$. It should be noted that this accumulation arises because, due to the existence of the constants of motion $I^{\rm MHD}$ (\ref{IMHD}) and $I^{\rm BGI}$ (\ref{IBGI}), the characteristic timescale for the evolution of the inclination angle $\chi$ is --- regardless of the specific braking model --- of the same order of magnitude as the timescale for the evolution of the pulsar's period $P$.

As for the BGI model itself, the following points should be noted. This model—whose core elements were formulated more than forty years ago (see Beskin et al., 1984)—incorporates several phenomenological constants. While the uncertainty in the value of $A$ is only 10–20\% (Novoselov et al., 2020) and thus cannot significantly alter the theory’s predictions, the parameter $\varepsilon$ remains largely free (for further details, see Beskin et al., 2017). Moreover, it is precisely this parameter that has a substantial impact on the number of observed interpulse pulsars.

As for the parameter $d$, although it is defined within a rather narrow range --- from 0.4 to 1 (Beskin et al., 1993) --- its influence on the number of orthogonal interpulse pulsars is quite significant. Indeed, in the general case, the observation of such pulsars (assuming a fully filled emission beam, $W_{\rm rad}$) follows the relationship $p \propto W_{\rm rad}^{2 - 2d}$ (\ref{p}); thus, the result is highly sensitive to the value of $d$. The same applies to the coefficient $a = 0.25$ in expression (\ref{BGIort}): even a 10\% change in this value makes it impossible to reconcile the predictions of the BGI theory with observational data. Nevertheless, as we have seen, the theoretical predictions align well with the data precisely when using the parameter values specified by the BGI theory.

Finally, it should be noted that we have not discussed here another potential test that could help evaluate the validity of a given evolutionary model. As shown in Section 3, a key distinction between the models lies in the exponent $\alpha$ in the relationship $Q_{P}(P) \propto P^{\alpha}$: it is negative in the MHD model ($\alpha = -0.67$), whereas it is positive in the BGI model ($\alpha = 0.33$). However, comparing the initial period distribution function with those from other studies requires a more detailed discussion. This is due, in part, to the difference between the complete sample of pulsars used in our work and the more restricted samples (pulsars associated with supernova remnants or those with known kinematic ages) that are typically used to estimate initial periods (Popov, Turolla, 2012; Igoshev et al., 2022).

In any case, one can predict that if the observed cumulative distribution of periods $P$ for the sample under consideration follows a power law \mbox{(${\cal N}_{\rm obs} \propto P^{\beta}$),} then the birth function must also follow a power law ($Q_{P}(P) \propto P^{\alpha}$), where $\alpha = \beta - 2.5$ in the MHD model, and $\alpha = \beta - 1.5$ in the BGI model. It should be noted, however, that determining the initial periods requires the use of evolutionary laws corresponding to the specific model under consideration.

\section*{ACKNOWLEDGMENTS}
The authors thank A.V.~Biryukov for a useful discussion, and A.V.~ Klimin for assistance with the calculations.

\end{document}